%% file: main.tex
\documentclass[11pt]{article}
\usepackage[a4paper,margin=24mm]{geometry}
\usepackage{amsmath,amssymb,bm,amsthm}
\usepackage{tikz}
\usepackage{microtype}
\usepackage[numbers,sort&compress]{natbib}
\usepackage{hyperref}
\hypersetup{hidelinks,pdfauthor={Cendikiawan Suryaatmadja},pdftitle={Loss of hyperbolicity at arbitrarily small curvature in the D to 4 scalar-tensor Einstein-Gauss-Bonnet theory}}
\numberwithin{equation}{section}
\allowdisplaybreaks[1]

\newcommand{\dd}{\mathrm d}
\newcommand{\N}{\mathsf N}
\newcommand{\Kh}{\hat K}
\newcommand{\Xh}{\mathsf X}
\newcommand{\Yh}{\mathsf Y}
\newcommand{\Hh}{\mathsf H}
\DeclareMathOperator{\tr}{tr}
\newcommand{\cA}{R_{0101}}
\newcommand{\cB}{R_{0202}}
\newcommand{\cC}{R_{1212}}
\newcommand{\cD}{R_{0212}}
\newcommand{\cE}{R_{2323}}
\newcommand{\cP}{\mathcal P}
\newcommand{\cQ}{\mathcal Q}
\newcommand{\GB}{\mathcal G}
\DeclareMathOperator{\adj}{adj}
\newcommand{\Kr}{\mathcal K}
\newcommand{\Kstar}{\mathcal K_*}
\newcommand{\Xstar}{\mathsf X_*}
\newcommand{\Ystar}{\mathsf Y_*}
\newcommand{\Zdisc}{\mathcal Z}
\newcommand{\Residual}{\mathfrak F}

\newtheorem{theorem}{Theorem}[section]

\title{Loss of hyperbolicity at arbitrarily small curvature in the $D\to4$\\
scalar--tensor Einstein--Gauss--Bonnet theory}
\author{Cendikiawan Suryaatmadja\\[8pt]
{\small Department of Physics and Astronomy, University of Waterloo,}\\
{\small Waterloo, Ontario N2L 3G1, Canada}\\[6pt]
{\small E-mail: \href{mailto:cendikiawan.suryaatmadja@uwaterloo.ca}{\texttt{cendikiawan.suryaatmadja@uwaterloo.ca}}}}
\date{}

\begin{document}
\maketitle
\begin{abstract}
We construct spherical vacuum solutions of scalar--tensor $D\to4$ Einstein--Gauss--Bonnet gravity in which the radial dilaton equation changes from hyperbolic to elliptic at arbitrarily small curvature and dilaton derivatives. Before the change of type, the physical modes have positive kinetic terms and real characteristic frequencies in every spatial direction. The radial dilaton speed diverges, yet the distance a radial signal can still travel tends to zero. Data on a finite spherical shell determine the incoming spherical solution without boundary data at the edges. The metric and dilaton admit an analytic continuation across the spacelike surface where hyperbolicity is lost. Every $C^2$ spherical vacuum continuation undergoes the same change of type.
\end{abstract}

\section{Introduction}
Can a gravitational field evolve from regular spatial data to a loss of hyperbolicity while the curvature is still arbitrarily small? We give an analytic vacuum example in scalar--tensor $D\to4$ Einstein--Gauss--Bonnet gravity. The gradient and Hessian of the gravitational scalar, called the dilaton here, can be made arbitrarily small as well.

We use the theory obtained by Kaluza--Klein reduction on a flat internal space~\cite{LuPang,Kobayashi2020}. A conformal counterterm yields an equivalent action~\cite{HKMP,Fernandes2020,Easson2020}. We take $\alpha>0$ and zero cosmological constant. The dilaton has no canonical kinetic term. About Minkowski spacetime with constant dilaton its quadratic kinetic term vanishes. Small curvature and small dilaton derivatives alone therefore give no positive lower bound on the kinetic coefficient. This is why results for small corrections to a nondegenerate scalar wave equation~\cite{KovacsReall} do not decide the question here.

Numerical studies of spherical collapse in other Horndeski theories have found evidence of loss of hyperbolicity~\cite{ripley,figueras}. In the theory studied here, perturbations of static black holes exhibit kinetic degeneracy~\cite{Tsujikawa} and unusual asymptotic behavior~\cite{langlois}. In our time-dependent solutions all physical modes initially have positive kinetic terms and real frequencies in every spatial direction. The radial dilaton equation becomes elliptic in finite proper time.

How can the solution remain smooth? Take the surface where the equation changes type as a slice of constant time. There the equation ceases to determine the dilaton's second time derivative, but it still determines the second radial derivative. We can therefore construct a solution on both sides of the surface by solving outwards and inwards from a timelike cylinder. We call the passage through this surface the crossing.

A separate question is whether an earlier spatial slice determines the solution up to the crossing. The difficulty is that the radial dilaton speed diverges. It grows only as the inverse square root of the time left, so its integral over that time tends to zero. If we take the initial slice sufficiently late, signals from the edges of a finite spherical shell cannot reach its middle before the crossing.

We prove uniqueness by following differences between two spherical solutions back to the shell along the same rays used to bound the travel distance.

\section{Vacuum theory and radial characteristics}
\subsection{The theory and the crossing variable}
The action is
\begin{equation}
 I=\frac1{16\pi G}\int\dd^4x\sqrt{-g}\left\{
 R+\alpha\left[\phi\GB+4G^{ab}\phi_a\phi_b
 -4(\nabla\phi)^2\Box\phi+2\big((\nabla\phi)^2\big)^2\right]\right\},
 \label{eq:action}
\end{equation}
where $\phi_a=\nabla_a\phi$, $\phi_{ab}=\nabla_a\nabla_b\phi$, and $\GB=R_{abcd}R^{abcd}-4R_{ab}R^{ab}+R^2$. Throughout, $\alpha>0$ and there is no matter field.

Write the spherical metric as
\begin{equation}
 g=g_{ij}\dd x^i\dd x^j+r^2\dd\Omega^2,
\end{equation}
where $r$ is the areal radius, $a,b,\ldots$ are spacetime indices, $i,j$ are orbit indices, and $D_i$ is the connection of the two-dimensional orbit metric $g_{ij}$. We work away from the centre, so $r>0$. Frame directions $0,1$ are future timelike and outward radial. Directions $2,3$ are tangent to the spheres. The full spacetime connection is denoted by $\nabla_a$.

The surface where the radial equation changes type can be located from the fields and their first derivatives. To see this, write
\begin{equation}
 \N_{ab}=\phi_{ab}+\phi_a\phi_b-\tfrac12g_{ab}(\nabla\phi)^2 .
 \label{eq:N}
\end{equation}
Spherical symmetry gives $\N^\theta{}_\theta=D r\cdot D\phi/r-\tfrac12(D\phi)^2$. Thus the angular component contains no second derivatives. Compare it with the angular sectional curvature $[1-(D r)^2]/r^2$ by defining
\begin{equation}
 \Kr=1+\frac{2\alpha[1-(D r)^2]}{r^2},\qquad
 \Kh=1-4\alpha\N^\theta{}_\theta,\qquad b=\Kh-\Kr .
 \label{eq:defs}
\end{equation}
The crossing in our solutions occurs at $b=0$.

\subsection{The radial dilaton equation}
The spherical metric equations determine the curvature components when $\Kh\ne0$. Substituting them into the dilaton equation leaves a single equation for the dilaton Hessian. Linearize this equation and keep only second derivatives of the perturbation. In the orthonormal frame the radial phase $p x^1-\omega x^0$ has wave covector $\varpi=(-\omega,p)$. The characteristic form is
\begin{equation}
 \cP(\omega,p)=\cP^{ij}\varpi_i\varpi_j=A\omega^2-2B\omega p+Cp^2,\qquad
 \Delta=B^2-AC .
 \label{eq:radial-form}
\end{equation}
Here $\omega=-\varpi_0$ is the frequency measured by $e_0$, $p=\varpi_1$ and $(A,B,C)=(\cP^{00},\cP^{01},\cP^{11})$. Up to a common positive factor, $A$ multiplies the second time derivative and $C$ the second radial derivative. The two characteristic directions are real and distinct when $\Delta>0$. When $\Delta<0$ the form is definite and the equation is elliptic.

Two identities from the vacuum equations explain the crossing. The first determines the change of type,
\begin{equation}
 \Delta=16b\Zdisc,\qquad
 \Zdisc\big|_{b=0}=\tfrac34\Kr(\Kr^2-1)(\Kr^2+3).
 \label{eq:disc-onshell}
\end{equation}
The function $\Zdisc$ depends only on $\Kr,\Kh$. If $0<\Kr<1$ at the crossing, $\Zdisc$ stays negative nearby. The radial equation is then hyperbolic for $b<0$ and elliptic for $b>0$.

The second identity fixes the direction in which the equation degenerates,
\begin{equation}
 \cP^{ij}D_j b=0\qquad (b=0).
 \label{eq:branch-normal}
\end{equation}
We will arrange for $\dd b$ to be timelike. In a frame normal to the crossing, Eq.~\eqref{eq:branch-normal} sets $A=B=0$. If $C\ne0$, the equation still fixes the second radial derivative. Thus the same surface is spacelike for the metric and characteristic for the dilaton.

Appendix~\ref{app:radial-identities} derives both identities from a single determinant. Appendix~\ref{app:radial-mode} identifies the radial mode in the full theory.
\clearpage

\section{A vacuum crossing at arbitrarily small curvature}
\begin{theorem}\label{thm:vacuum-encounter}
For every $\alpha>0$, there are analytic spherical vacuum constraint data on a finite spatial annulus whose development reaches a spacelike surface $\Kh=\Kr$ in finite proper time. The data and their development have the following properties, with smallness evaluated at a marked sphere on the surface.
\begin{enumerate}
\item All components of $\alpha R_{abcd}$, $\sqrt\alpha\phi_a$ and $\alpha\phi_{ab}$ at the marked sphere can be made arbitrarily small in a regular orthonormal frame.
\item In the incoming region, the physical kinetic coefficients are positive and characteristic frequencies are real in every spatial direction.
\item The annular data determine the incoming spherical solution near the marked sphere without lateral boundary data. In that incoming domain, the solution is unique among spherical $C^3$ solutions in conformal orbit coordinates aligned on the initial slice.
\item An analytic continuation across the surface exists. Every spherical vacuum continuation of this development that is $C^2$ across the surface enters a region where the radial dilaton equation is elliptic.
\end{enumerate}
\end{theorem}

We construct the solution first and obtain the spatial data by restricting it to an earlier slice. Then we show that those data determine the incoming solution. Throughout, $\alpha$ is fixed. Taking $\zeta\to0$ below makes the curvature and the dilaton derivatives small at the marked sphere. Approaching the crossing in time is a separate limit, taken at fixed $\zeta>0$.

\subsection{Construction at the crossing}
\label{sec:cylinder}
We need the solution to pass from $b<0$ to $b>0$ towards the future, with $C<0$ at the crossing. The sign of the first time derivative of the dilaton will fix the direction of crossing. Its second time derivative will fix the radial sign.

Use conformal orbit coordinates
\begin{equation}
 \dd s^2=e^{2\varrho}(-\dd T^2+\dd z^2)+r^2\dd\Omega^2,
 \qquad e_0=e^{-\varrho}\partial_T,\quad e_1=e^{-\varrho}\partial_z .
\end{equation}
Subscripts $T,z$ on $r,\varrho,b$ denote partial derivatives. For the dilaton we write partial derivatives explicitly, reserving $\phi_{ab}$ for the covariant Hessian.

\paragraph{Placing the sphere on the crossing.}
On the timelike cylinder $z=0$ prescribe
\begin{equation}
 \varrho=\varrho_z=0,\qquad
 \phi(T,0)=f(T),\qquad \partial_z\phi(T,0)=0 .
 \label{eq:vac-cylinder}
\end{equation}
Here $T$ is proper time. Both first derivatives of $\varrho$ vanish on the cylinder, so the orbit Christoffel symbols vanish there. In particular $\phi_{00}=f''$ and $\phi_{01}=0$. The condition on $\partial_z\phi$ leaves $\partial_z^2\phi$ free for the equation to determine.

Mark the sphere $T=z=0$ and denote values there by a star. Take $r=\sqrt\alpha$, $r_T=0$, $f(0)=0$ and $\sqrt\alpha f'(0)=\zeta>0$ there. Equation~\eqref{eq:defs} gives $\Kh=1-2\zeta^2$ and $\Kr=1+2(1-r_z^2)$. Setting them equal and choosing the outward sign gives
\begin{equation}
 r_z=\sqrt{1+\zeta^2},\qquad
 \Kstar=1-2\zeta^2 .
 \label{eq:vac-scalar-first}
\end{equation}
Thus $0<\Kstar<1$ for sufficiently small $\zeta$.

\paragraph{Choosing the second time derivative.}
Write the radial and temporal components of $\N$ in the same units as $\Kh$,
\begin{equation}
 \Xh=1-4\alpha\N^1{}_1,\qquad
 \Yh=1-4\alpha\N^0{}_0 .
 \label{eq:orbit-defs}
\end{equation}
At the marked sphere the mixed component vanishes and $b=0$. The dilaton equation then factors as
\begin{equation}
 (\Xstar-x_*)(x_*-\Ystar)=0,\qquad
 x_*=\frac{3-\Kstar^2}{2\Kstar}>\Kstar .
 \label{eq:marked-product}
\end{equation}
We control $\Ystar=1+4\alpha f''(0)+2\zeta^2$ through the cylinder data. Choosing $\Ystar<x_*$ forces $\Xstar=x_*$ and so determines $\partial_z^2\phi$.

To obtain a strict sign also for angular waves, we take $\Ystar$ below $\Kstar$ by $1-\Kstar$ (Section~\ref{sec:physical-signs}). This fixes $f''(0)$, so a quadratic suffices,
\begin{equation}
 \Ystar=2\Kstar-1,\qquad
 f(T)=\frac{\zeta T}{\sqrt\alpha}-\frac{3\zeta^2 T^2}{4\alpha}.
 \label{eq:small-parameters}
\end{equation}
The same positive difference $\Xstar-\Ystar$ gives both signs at the marked sphere,
\begin{equation}
 C=-4\Kstar^2(\Xstar-\Ystar)<0,\qquad
 \sqrt\alpha\, b_T=\zeta(\Xstar-\Ystar)>0,\qquad b_z=0 .
 \label{eq:vac-seed-signs}
\end{equation}
Thus $\dd b$ is timelike and the hyperbolic region lies to the past. Appendix~\ref{app:radial-identities} derives Eqs.~\eqref{eq:marked-product} and~\eqref{eq:vac-seed-signs}.

\paragraph{Solving away from the cylinder.}
The two metric constraints on the cylinder keep $r_z$ constant and give one ordinary differential equation for $r(T,0)$. This supplies each field and its first radial derivative there. Since $C\ne0$, the dilaton equation determines $\partial_z^2\phi$ near the marked sphere. Two metric equations then give $r_{zz}$ and $\varrho_{zz}$. The Cauchy--Kowalevski theorem yields an analytic solution on both sides of the cylinder. Appendix~\ref{app:existence} gives the equations and proves that the two constraints continue to hold.

\subsection{Small curvature and dilaton derivatives}
At the marked sphere $\Xstar=1+4\zeta^2+O(\zeta^4)$. Equations~\eqref{eq:vac-scalar-first} and~\eqref{eq:small-parameters} then give
\begin{equation}
 4\alpha\N^a{}_b
 =\operatorname{diag}(1-\Ystar,1-\Xstar,1-\Kstar,1-\Kstar)
 =\zeta^2\operatorname{diag}(4,-4,2,2)+O(\zeta^4).
\end{equation}
Since $\sqrt\alpha\,\phi_a=(\zeta,0,0,0)$, subtracting the gradient terms in Eq.~\eqref{eq:N} gives $\alpha\phi_{ab}=O(\zeta^2)$.

At the mark $\alpha\cE=(\Kstar-1)/2=-\zeta^2$. Setting $b=0$ in Eq.~\eqref{eq:gl-orbit} gives $\cD=0$ and $\alpha\cB=-\alpha\cC=O(\zeta^2)$. In the angular equation~\eqref{eq:feq} the coefficient of $\cA$ tends to one and all other terms are $O(\zeta^2/\alpha)$. Thus $\alpha R_{abcd}=O(\zeta^2)$ in this frame.

\subsection{The sign of the time coefficient}
Fix a small positive $\zeta$. The sign of $A$ just before the crossing depends on the time slices. To see the difficulty with the cylinder time $T$, write the crossing as $T=T_\times(z)$. By Eq.~\eqref{eq:vac-seed-signs} this graph is analytic with $T_\times'(0)=0$ and $|T_\times'|<1$ nearby. Its normal $\dd T-T_\times'\dd z$ lies in the kernel of $\cP$, so on the graph $\cP^{TT}=(T_\times')^2\cP^{zz}$. Since $\cP^{zz}<0$, wherever the graph tilts the time coefficient is already negative just before the crossing.

We take $t=0$ and $y=z$ on the crossing. Extend $t+y$ along the rays of constant $T+z$ and $t-y$ along those of constant $T-z$, keeping each label fixed. This preserves the conformal form of the metric. Along the graph $\dd(t\pm y)/\dd(T\pm z)=1/(1\pm T_\times')$, so the new coordinates are regular and the frame is unchanged at the marked sphere. Henceforth we use the frame $e^{-\varrho}(\partial_t,\partial_y)$ with $\varrho$ the new conformal exponent.

On a short closed interval of the crossing we have $b_t>0$, $\Zdisc<0$ and $C<0$ by continuity. Since $\dd b$ is proportional to $\dd t$ there, Eq.~\eqref{eq:branch-normal} gives $A=B=0$ on the whole interval. Differentiating $\Delta=B^2-AC=16b\Zdisc$ at $t=0$ gives
\begin{equation}
 \partial_t\Delta(0,y)=16(b_t\Zdisc)(0,y)=-C(0,y)\,\partial_t A(0,y)<0.
 \label{eq:time-zero}
\end{equation}
Since $C<0$, both derivatives are negative. By compactness, $A$ and $\Delta$ are positive just before the crossing and vanish linearly, uniformly on this interval. The sign of $A$ fixes the kinetic sign of the dilaton. The rate of vanishing determines how far a radial signal can travel.

\subsection{Physical modes in every propagation direction}
\label{sec:physical-signs}
We now allow arbitrary perturbations of the spherical background. Do oblique and angular waves also have real frequencies in this same frame?

Fix a spatial unit vector $s$. For a wave covector $\varpi=(-\omega,ps)$ the two tensor polarizations and the dilaton have a joint characteristic matrix
\begin{equation}
 \cQ(\omega,p)=\omega^2\mathbf K-\omega p\,\mathbf T+p^2\mathbf S .
\end{equation}
The three matrices are real symmetric and can depend on $s$. Here $\mathbf K$ is the kinetic matrix in the quadratic action after the constraints have been imposed. We will show that $\mathbf K$ is positive definite and $\mathbf S$ negative definite.

Both tensor signs are positive at the pure time covector $\varpi=(-1,0)$ and negative at the spatial covector $\varpi=(0,s)$, as in Einstein gravity. To find the third sign, solve the metric equations for a unit dilaton perturbation and substitute the response in $\alpha\,\delta E_\phi$. Appendix~\ref{app:spatial} derives this test by completing the square in the two tensor amplitudes.

\paragraph{Time derivatives.}
At $(\omega,p)=(1,0)$ the metric response is invariant under rotations about the radial axis. Thus the radial calculation already gives the remaining coefficient, which is exactly $A/\Kh^2$ by Appendix~\ref{app:radial-mode}. It is positive by Eq.~\eqref{eq:time-zero} on the incoming side. We need the exact expression here because the coefficient vanishes at the crossing.

\paragraph{Spatial derivatives.}
Here we can check a strict sign at the marked sphere. The coupling between the metric and the dilaton is $O(\zeta^2)$ in both equations. The metric response is therefore $O(\zeta^2)$, and substituting it back changes the scalar coefficient by only $O(\zeta^4)$. Let $s_1$ denote the radial component of $s$. Appendix~\ref{app:spatial} gives the remaining coefficient
\begin{equation}
 -4\big[(\Kstar-\Ystar)+3(1-\Kstar)s_1^2\big]+O(\zeta^4)
 =-8\zeta^2(1+3s_1^2)+O(\zeta^4).
 \label{eq:angular-sign}
\end{equation}
The least negative leading term occurs for an angular wave, $s_1=0$. This explains the choice of $f''(0)$ in Eq.~\eqref{eq:small-parameters}. Taking $\Ystar=\Kstar$ would have passed the radial test but left no leading term for this wave. Our choice leaves a negative term of order $\zeta^2$ in every direction. The estimate is uniform in $s$, so for sufficiently small fixed $\zeta>0$ the spatial signs persist in a neighbourhood of the marked sphere.

\paragraph{Real frequencies.}
Let $\omega$ be a characteristic frequency at real $p\ne0$. Fix a nonzero, possibly complex vector $e$ in the kernel of $\cQ(\omega,p)$. The quadratic $e^*\cQ(\omega',p)e$ in $\omega'$ has real coefficients, positive leading coefficient and negative constant term. Its two roots are therefore real, and one of them is $\omega$. This pointwise argument allows mixed time--space terms. It gives no nonspherical well-posedness theorem.

\subsection{Evolution from earlier spatial data}
\label{sec:incoming-evolution}
We return to spherical evolution. How wide must the initial annulus be to keep signals from its edges away from the marked sphere?

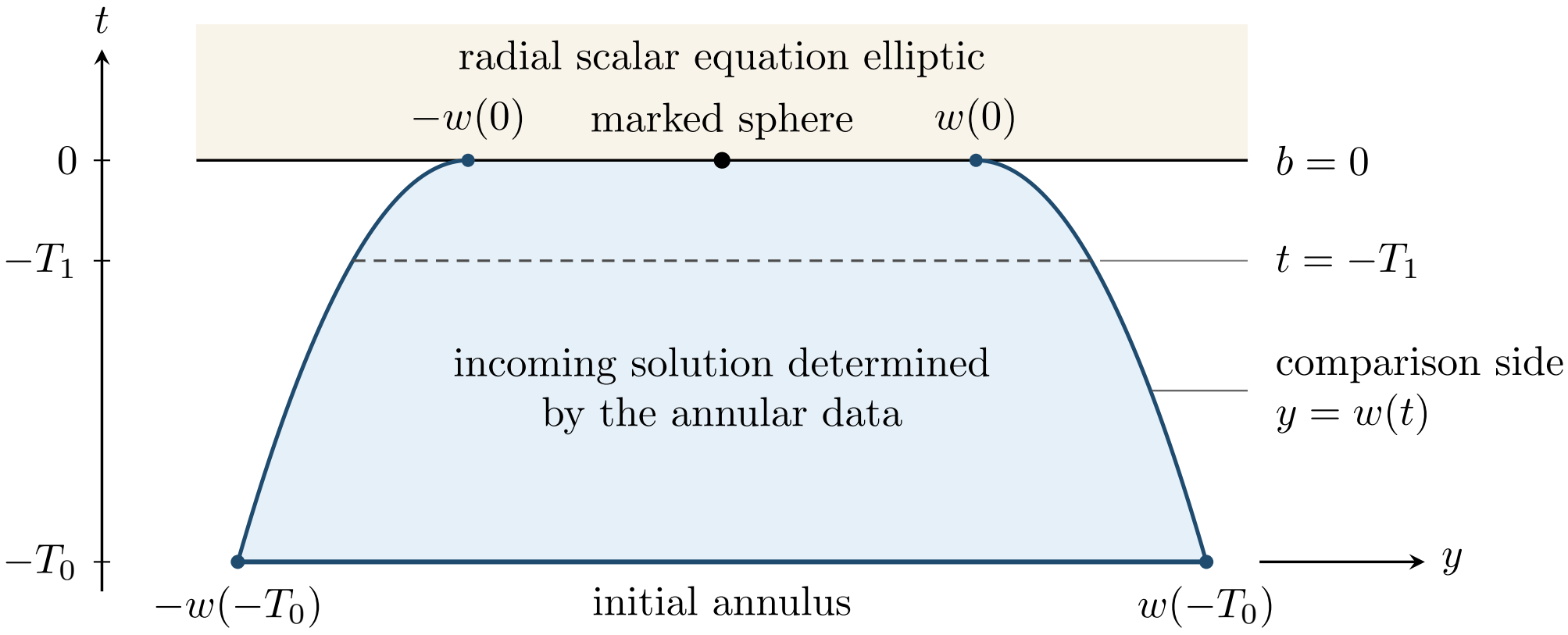
\begin{figure}[tbp]
 \centering
 \input{figures/annulus.tex}
 \caption{Each point represents a sphere. The sides of the shaded region move inward faster than the metric and radial dilaton characteristics. The dashed slice ends the comparison at a time when both speeds are finite. The time and radial scales differ.}
 \label{fig:annulus}
\end{figure}

\paragraph{The distance a signal can travel.}
A radial front moving at speed $v=\dd y/\dd t$ has normal $\dd y-v\,\dd t$. The common conformal factor cancels from Eq.~\eqref{eq:radial-form}, so we may take $(\omega,p)=(v,1)$. The two radial dilaton speeds satisfy
\begin{equation}
 Av^2-2Bv+C=0,\qquad
 v_\pm=\frac{B\pm\sqrt\Delta}{A}.
\end{equation}
Since $B=O(t)$ and $A$ and $\Delta$ vanish linearly, both speeds grow in magnitude as $(-t)^{-1/2}$. Choose a constant $c_v>0$ so that $|v_\pm|$ and the metric light speed $1$ are strictly less than $c_v/\sqrt{-t}$ on the incoming patch. The remaining distance from time $t<0$ is bounded by
\begin{equation}
 \int_t^0\frac{c_v}{\sqrt{-s}}\,\dd s=2c_v\sqrt{-t}.
\end{equation}
Let $w(0)>0$ be the coordinate half-width we wish to retain at the crossing. Adding the travel bound at each end gives the region in Fig.~\ref{fig:annulus},
\begin{equation}
 I(t)=[-w(t),w(t)],\qquad w(t)=w(0)+2c_v\sqrt{-t}.
\end{equation}
Choose $w(0)$ small and then $T_0>0$ small enough that the region fits in the analytic patch. At $t=-T_0$ the induced metric, second fundamental form, dilaton and its normal derivative on $I(-T_0)$ give analytic data satisfying the vacuum constraints. The proper time to the marked sphere along $y=0$ is $\int_{-T_0}^0 e^{\varrho(t,0)}\,\dd t<\infty$.

Trace a dilaton ray, a metric null ray or a line of constant $y$ backwards from $y(t)\in I(t)$, $t<0$. At any earlier time $s$ the speed bound gives $|y(s)-y(t)|<w(s)-w(t)$, so $|y(s)|<w(s)$. Each path reaches the annulus without meeting a side.

\paragraph{Why these same rays prove uniqueness.}
Compare the constructed solution with any spherical $C^3$ vacuum solution with the same data. We align their null coordinates on the annulus. This requires no knowledge of a future crossing in the second solution. Stop at $t=-T_1<0$, as in Fig.~\ref{fig:annulus}, and suppose the whole region up to this slice lies in both charts.

The key is to differentiate the dilaton equation along the spatial slice \emph{before} subtracting the two equations. This puts the coefficients of the known solution on the highest derivatives of the differences. Third derivatives of the second solution multiply only lower order differences. Appendix~\ref{app:comparison} shows how to follow two combinations of the differences in $4\alpha\N_{01}$ and $\Xh$ along the known rays $v_\pm$. These are the variables containing the mixed and radial second derivatives of $\phi$. The other differences can be followed along metric null rays and lines of constant $y$.

Let $S(t)$ be the maximum on $I(t)$ of the sum of absolute differences in the fields, their first derivatives, $4\alpha\N_{01}$ and $\Xh$. The sources along all the paths are bounded by a constant times $S(t)$. Integrating from identical data gives
\begin{equation}
 S(t)\le c\int_{-T_0}^t S(s)\,\dd s .
 \label{eq:comparison}
\end{equation}
The integral starts at zero and its derivative is at most $c$ times the integral itself. It therefore remains zero, giving $S=0$. No data on the curved sides enter this estimate. We need no uniform bound on $c$ as $T_1\to0$. For a second solution defined on the incoming region, agreement on each truncation gives agreement throughout.

\subsection{Why every continuation enters the elliptic region}
The incoming solution fixes both $b$ and $\dd b$ at the crossing in every $C^2$ spherical vacuum continuation, since $b$ contains only first derivatives. By Eq.~\eqref{eq:vac-seed-signs}, $\dd b$ is timelike and positive on future timelike vectors at the marked sphere. Along a smooth future timelike field transverse to the crossing, this derivative stays positive nearby. Its integral curves therefore enter $b>0$. Since $\Zdisc$ stays negative, Eq.~\eqref{eq:disc-onshell} forces the radial dilaton equation to be elliptic there. Section~\ref{sec:cylinder} provides one analytic continuation. This proves Theorem~\ref{thm:vacuum-encounter}.

\section{Discussion}
At the marked sphere the radial characteristic form reduces to $Cp^2$. The surviving radial derivative permits a smooth vacuum solution through the crossing. On the far side the form is definite. No change of orbit coordinates can restore radial hyperbolicity there.

The dilaton kinetic coefficient tends to zero both on approach to the crossing and in the flat, constant-dilaton limit. It remains open whether the continuation is unique and whether the crossing can be reached from a complete initial slice with a regular centre and an asymptotically flat end.

\clearpage
\appendix
\section{Vacuum equations and analytic construction}
\subsection{Field equations}
Our normalization of the field equations is
\begin{equation}
 E_{ab}=\frac{16\pi G}{\sqrt{-g}}\frac{\delta I}{\delta g^{ab}}=0,
 \qquad
 \alpha E_\phi=-\frac{16\pi G}{\sqrt{-g}}\frac{\delta I}{\delta\phi}=0.
\end{equation}
We use the determinant convention for the generalized Kronecker delta. After integration by parts and use of the Bianchi identity, the variation of Eq.~\eqref{eq:action} gives
\begin{equation}
 \begin{aligned}
 E^a{}_b&=G^a{}_b+\alpha\left(
  \delta^{acdm}_{befn}R^{ef}{}_{cd}\N^n{}_m
   +2\delta^{acm}_{ben}\N^e{}_c\N^n{}_m\right),\\
 E_\phi&=-\GB+8G^{ab}\N_{ab}
   -8\left[(\tr\N)^2-\tr(\N^2)\right].
 \end{aligned}
 \label{eq:compact}
\end{equation}
Both traces are over the spacetime indices of $\N^a{}_b$.

In spherical symmetry there are five independent orthonormal curvature components. We use
\begin{equation}
 \cA=-\tfrac12\,{}^{(2)}R,\qquad
 R_{i2j2}=-\frac{D_iD_jr}{r},\qquad
 \cE=\frac{\Kr-1}{2\alpha},
 \label{eq:warped}
\end{equation}
where \({}^{(2)}R\) is the scalar curvature of the orbit metric. With $\Hh=4\alpha\N_{01}$ and $\Xh,\Yh$ as in Eq.~\eqref{eq:orbit-defs}, the metric equations in Eq.~\eqref{eq:compact} take the form
\begin{equation}
 \begin{aligned}
 4\alpha E^0{}_0&=-8\alpha\Kh\cC+2b\Xh+(\Kh-1)(\Kh-3),\\
 4\alpha E^1{}_1&= 8\alpha\Kh\cB+2b\Yh+(\Kh-1)(\Kh-3),\\
 2\alpha E^0{}_1&=-4\alpha\Kh\cD-b\Hh ,
 \end{aligned}
 \label{eq:gl-orbit}
\end{equation}
\begin{equation}
 \begin{aligned}
 E^\theta{}_\theta&=\Kh\cA+\Xh\cB-\Yh\cC+2\Hh\cD\\
 &\quad+\frac{(\Kh-1)(\Xh+\Yh-2)+(\Xh-1)(\Yh-1)+\Hh^2}{4\alpha}.
 \end{aligned}
 \label{eq:feq}
\end{equation}
For $\Kh\ne0$ the three orbit equations in vacuum determine $\cB,\cC,\cD$. The angular equation then fixes $\cA$.

The trace of the metric equation and the dilaton equation satisfy the off-shell identity
\begin{equation}
 \begin{aligned}
 E^a{}_a+\tfrac\alpha2E_\phi&=-R-\tfrac\alpha2\GB,\\
 R&=-2\cA-4\cB+4\cC+2\cE,\\
 \GB&=-8\cA\cE-16\cB\cC+16\cD^2 .
 \end{aligned}
 \label{eq:trace}
\end{equation}

\subsection{The radial equation and the normal to the crossing}
\label{app:radial-identities}

\paragraph{The determinant.}
Put $q=(3-\Kh^2)/2$ and $\Sigma=\Kh^2-3\Kr b$. Substituting the vacuum curvatures from Eqs.~\eqref{eq:gl-orbit} and~\eqref{eq:feq} into Eq.~\eqref{eq:trace} gives
\begin{equation}
 \Residual:=\alpha^2 \Kh^2 E_\phi\big|_{E^a{}_b=0}
 =-\Sigma(\Xh\Yh+\Hh^2)+(\Kh q-3b)(\Xh+\Yh)-q^2+3\Kh b=0 .
 \label{eq:C}
\end{equation}
In the region of interest $\Kh$ is close to $\Kr>0$, so $\Sigma>0$. To absorb the linear term, shift both diagonal variables by $x=(\Kh q-3b)/\Sigma$. The tensor $L_{ij}=(1-x)g_{ij}-4\alpha\N_{ij}$ then has orthonormal components
\begin{equation}
 L=\begin{pmatrix}x-\Yh&-\Hh\\-\Hh&\Xh-x\end{pmatrix},
 \qquad \Residual=\Sigma\det L+\frac{b\Zdisc}{\Sigma}.
 \label{eq:two-rows}
\end{equation}
Expanding the determinant cancels all second derivatives in
\begin{equation}
 \begin{aligned}
 \Sigma\Residual-\Sigma^2\det L
 &=\Sigma(-q^2+3\Kh b)+(\Kh q-3b)^2\\
 &=3b\big[\Kr q^2+\Kh\Sigma-2\Kh q+3b\big]=b\Zdisc .
 \end{aligned}
\end{equation}
This defines $\Zdisc$ without dividing by $b$. At $\Kh=\Kr$ the bracket is $\Kr(q^2+\Kr^2-2q)$, giving the value in Eq.~\eqref{eq:disc-onshell}.

\paragraph{The characteristic form.}
Vary the orbit Hessian of $\phi$ at fixed fields and first derivatives. Only $L$ varies in Eq.~\eqref{eq:two-rows}, with $\delta L_{ij}=-4\alpha\,\delta(D_iD_j\phi)$. Differentiating the determinant gives $\delta\Residual=\alpha\cP^{ij}\delta(D_iD_j\phi)$ with
\begin{equation}
 (\cP^{ij})=\begin{pmatrix}A&B\\B&C\end{pmatrix}
 =-4\Sigma\adj L
 =-4\Sigma\begin{pmatrix}\Xh-x&\Hh\\ \Hh&x-\Yh\end{pmatrix}.
 \label{eq:abc}
\end{equation}
A two-by-two matrix and its adjugate have the same determinant. On a solution $\Residual=0$ we thus have $\Delta=-16\Sigma^2\det L=16b\Zdisc$.

\paragraph{The normal.}
Completing the square in Eq.~\eqref{eq:defs} gives
\[
 \upsilon_i=D_i r-rD_i\phi,\qquad
 \mathcal B:=\upsilon_i\upsilon^i-1=\frac{r^2 b}{2\alpha}.
\]
Differentiate the identity for $\mathcal B$ before setting $b=0$. The result is
\begin{equation}
 rD_i b+2bD_i r
 =4\alpha\left(\frac{D_iD_j r}{r}
       -\N_{ij}-g_{ij}\N^\theta{}_\theta\right)\upsilon^j .
\end{equation}
On $b=0$, Eq.~\eqref{eq:gl-orbit} gives
$D_iD_jr/r=(\Kr-1)(3-\Kr)g_{ij}/(8\alpha\Kr)$ and $x=(3-\Kr^2)/(2\Kr)$. Hence
\begin{equation}
 rD_i b=L_{ij}\upsilon^j,\qquad
 r\cP^{ij}D_j b=-4\Sigma(\det L)\upsilon^i=0 .
 \label{eq:normal-calculation}
\end{equation}
The first equality puts $\dd b$ in the column space of $L$. The second follows from $(\adj L)L=(\det L)\mathbf1$ and proves Eq.~\eqref{eq:branch-normal}.

\paragraph{The marked sphere.}
Here $\Hh=b=0$, so $\det L=0$ becomes Eq.~\eqref{eq:marked-product}. The choice $\Ystar<x_*$ leaves just one nonzero entry, $L_{00}=\Xstar-\Ystar$. The adjugate puts this entry in the radial position, giving $C=-4\Kstar^2 L_{00}$. In Eq.~\eqref{eq:normal-calculation} the same entry multiplies $\upsilon^0=\zeta$, giving $\sqrt\alpha\,b_T=L_{00}\zeta$ and $b_z=0$.

\subsection{Existence through the crossing}
\label{app:existence}
On the cylinder of Eq.~\eqref{eq:vac-cylinder} we have $\Hh=0$. The $01$ and $11$ metric equations~\eqref{eq:gl-orbit} on the cylinder give
\begin{equation}
 (r_z)_T=0,\qquad
 r_{TT}=\frac{r}{8\alpha\Kh}
       \big[2b\Yh+(\Kh-1)(\Kh-3)\big].
 \label{eq:cylinder-ode}
\end{equation}
Thus $r_z$ is constant there. Since $\Yh=1+4\alpha(f''+f'^2/2)$ and $\Kh=1+4\alpha r_T f'/r-2\alpha f'^2$, the second equation is an analytic ordinary differential equation for $r(T,0)$ near the mark.

\paragraph{The equations solved radially.}
Let $R^{\mathrm{eq}}_{0202}$, $R^{\mathrm{eq}}_{1212}$ and $R^{\mathrm{eq}}_{0212}$ denote the expressions supplied by Eq.~\eqref{eq:gl-orbit}, and $R^{\mathrm{eq}}_{0101}$ the result of substituting them into the angular metric equation. With the cylinder data of Section~\ref{sec:cylinder}, we solve
\begin{equation}
 \begin{aligned}
 \Residual&=0,\\
 r_{TT}-r_{zz}&=-e^{2\varrho}r(R^{\mathrm{eq}}_{0202}-R^{\mathrm{eq}}_{1212}),\\
 \varrho_{TT}-\varrho_{zz}&=-e^{2\varrho}R^{\mathrm{eq}}_{0101}.
 \end{aligned}
 \label{eq:vac-evolution}
\end{equation}
The last two equations prescribe the difference $\cB-\cC$ and the orbit curvature $\cA$, by Eq.~\eqref{eq:warped}. The first equation is affine in $\partial_z^2\phi$ with coefficient $\alpha e^{-2\varrho}C$, nonzero at the mark by Eqs.~\eqref{eq:abc} and~\eqref{eq:vac-seed-signs}. It fixes $\Xh$, after which the last two equations give $r_{zz}$ and $\varrho_{zz}$.

All right sides are analytic in the fields and derivatives of order at most two containing at most one $z$ derivative. The field values and their first radial derivatives are analytic on $z=0$ by Eqs.~\eqref{eq:vac-cylinder}, \eqref{eq:small-parameters} and~\eqref{eq:cylinder-ode}. These are the hypotheses of the Cauchy--Kowalevski theorem~\cite[Cor.~20]{CK}. We obtain an analytic solution of Eq.~\eqref{eq:vac-evolution} near the mark for every sufficiently small fixed $\zeta>0$.

\paragraph{Propagation of the constraints.}
We still have to show that the actual curvatures agree with the expressions used in this system. The last two equations imply
\[
 \cA=R^{\mathrm{eq}}_{0101},\qquad
 \cB-R^{\mathrm{eq}}_{0202}=\cC-R^{\mathrm{eq}}_{1212}.
\]
By Eq.~\eqref{eq:gl-orbit} the orbit part of the metric residual is thus trace free, with
\begin{equation}
 E^z{}_z=-E^T{}_T=2\Kh(\cC-R^{\mathrm{eq}}_{1212}),\qquad
 E^z{}_T=-E^T{}_z=2\Kh(\cD-R^{\mathrm{eq}}_{0212}).
 \label{eq:residuals}
\end{equation}
Both components vanish on the cylinder by Eq.~\eqref{eq:cylinder-ode}. Since $\Kh\ne0$, all curvature errors are linear in these two components. Equations~\eqref{eq:feq} and~\eqref{eq:trace} then express $E^\theta{}_\theta$ and $E_\phi$ as polynomials in them with analytic coefficients. If both residuals vanish, the metric equations hold and $\Residual=0$ gives $E_\phi=0$. Thus neither polynomial has a constant term.

For $j=T,z$ the diffeomorphism identity
\[
 \nabla_a E^a{}_j=\tfrac\alpha2 E_\phi\,\partial_j\phi
\]
determines $\partial_z E^z{}_j$ from $-\partial_T E^T{}_j$ and terms that vanish with the two residuals in Eq.~\eqref{eq:residuals}. Their tangential derivatives vanish on the cylinder, so their first radial derivatives vanish there as well. Repeated radial differentiation gives the same conclusion at every order. By analyticity both residuals vanish nearby, proving all the vacuum equations.

\section{The physical kinetic and spatial signs}
We first eliminate the constraints in the action. We then show why the two tensor signs follow by continuity, leaving only the dilaton coefficient to compute.

\subsection{The principal quadratic form}
Freeze the coefficients at a point and retain the terms with two derivatives of the perturbations. Replace $\partial_a\partial_b$ by $\varpi_a\varpi_b$, with $\varpi=(-\omega,ps)$. For covariant perturbations $h_{ab}=\delta g_{ab}$ and $\psi=\delta\phi$ the quadratic form is
\begin{equation}
 h_{ab}\delta E^{ab}+\alpha\psi\,\delta E_\phi .
 \label{eq:pairing}
\end{equation}
Varying Eq.~\eqref{eq:compact} gives the metric block and scalar row
\begin{equation}
 \begin{aligned}
 \delta E^a{}_b\big|_{\psi=0}
 &\simeq-\tfrac14\big(\delta^{acd}_{bef}
            -4\alpha\delta^{acdm}_{befn}\N^n{}_m\big)
                \delta R^{ef}{}_{cd},\\
 \delta E_\phi&\simeq
 -\delta\GB+8\N_{ab}\delta G^{ab}
 +8\big[G^{ab}-2(g^{ab}\tr\N-\N^{ab})\big]
                   \varpi_a\varpi_b\psi .
 \end{aligned}
 \label{eq:full-symbol}
\end{equation}
In particular, varying the connection in $\N$ produces only first derivatives of $h_{ab}$. The metric part of the second row contains either a background curvature in $\delta\GB$ or a factor $\N$.

The minus sign in the first variation with respect to $(g_{ab},\phi)$ cancels the minus sign from two Fourier derivatives. Thus Eq.~\eqref{eq:pairing} gives the principal quadratic action with factor $\sqrt{-g}/(32\pi G)$ and Hermitian pairing for complex amplitudes. Symmetry of the second variation fixes the mixed column as the transpose of the metric part of $\alpha\delta E_\phi$.

Fix a unit spatial direction $s$ and let $I,J$ denote the two spatial axes perpendicular to $s$. At principal order the gauge change
$h_{ab}\mapsto h_{ab}+\varpi_a v_b+\varpi_b v_a$
leaves $\psi$ unchanged. It contributes zero to the linearized curvature
\[
 \delta R_{abcd}\simeq\tfrac12(
 \varpi_b\varpi_c h_{ad}+\varpi_a\varpi_d h_{bc}
 -\varpi_a\varpi_c h_{bd}-\varpi_b\varpi_d h_{ac}).
\]
It is therefore in the kernel of the full form. For $p\ne0$ we can impose $h_{sa}=0$ uniquely by fixing first $v_s$, then $v_I,v_0$. We divide only by $p$ and numerical factors, so the gauge works even at zero or complex frequency and at metric-null covectors. The omitted variations are combinations of retained variations and gauge directions, so no equation is lost.

Write $h_{IJ}=d\,\delta_{IJ}/2+t_{IJ}$, with $t_{IJ}$ traceless. Contracting the curvature variation in the Einstein part gives
\begin{equation}
 h^{ab}\delta G_{ab}\simeq
 p^2\Big(\sum_I|h_{0I}|^2-h_{00}d\Big)+(p^2-\omega^2)
          \left(\frac{d^2}{4}-\frac{|t|^2}{2}\right).
 \label{eq:einstein-gauge}
\end{equation}

\subsection{Eliminating the constraints}
The gauge $h_{sa}=0$ requires $p\ne0$. At the pure time covector we can set $h_{0a}=0$ instead. To relate the gauges consider
\begin{equation}
 \chi=p^2 h_{00}+2p\omega h_{0s}+\omega^2 h_{ss},
 \qquad w_I=p h_{0I}+\omega h_{sI}.
 \label{eq:gauge-change}
\end{equation}
They are invariant under the gauge change above. Indeed, $\varpi$ annihilates $p e_0+\omega s$. Contracting both slots of $h$ with this vector gives $\chi$. Contracting the second slot with a transverse axis instead gives $w_I$. With $\bm{z}$ denoting the two independent components of $t_{IJ}$ and the dilaton amplitude, put $u=(d,\bm{z})^{\mathsf T}$ in block notation. The seven variables $(\chi,w,u)$ describe either representative,
\[
 \begin{array}{c|cc}
       & \chi & w_I\\ \hline
 h_{sa}=0\ (p\ne0)&p^2 h_{00} &p h_{0I}\\
 h_{0a}=0\ (\omega\ne0)&\omega^2 h_{ss}&\omega h_{sI}.
 \end{array}
\]

Each coefficient of the quadratic form in $(\chi,w,u)$ can have only powers of $p$ in its denominator in the first calculation, and only powers of $\omega$ in the second. The two expressions agree wherever $p\omega\ne0$, so the coefficients are polynomials. Since the original form is homogeneous of degree two in $(\omega,p)$, $\chi$ already accounts for two powers and $w$ for one. There can be no $\chi^2$ or $\chi w$ term. The form must be
\begin{equation}
 2\chi\,a^{\mathsf T}u+w^{\mathsf T}\mathbf{B} w+
 2w^{\mathsf T}\mathbf{C} u+u^{\mathsf T}\mathbf{H} u,
 \quad \mathbf{C}=p\mathbf{C}_0-\omega \mathbf{C}_1 ,
\end{equation}
where the column $a$ and the matrix $\mathbf{B}$ are independent of $(\omega,p)$, and $\mathbf{H}$ is quadratic in them. The identity extends to both test covectors.

In the Einstein limit $a_d=-1/2$ and $\mathbf B=\mathbf1$ by Eq.~\eqref{eq:einstein-gauge}. Hence $a_d\ne0$ and $\mathbf B>0$ near the marked sphere for sufficiently small $\zeta$. The constraint $a^{\mathsf T}u=0$ determines $d$ in terms of $\bm z$ independently of frequency. The shift equation gives $w=-\mathbf B^{-1}\mathbf C u$. In the coordinates $\bm z$ the reduced quadratic form is therefore
\begin{equation}
 \bm z^{\mathsf T}\cQ(\omega,p)\bm z
 =\left.u^{\mathsf T}(\mathbf H-\mathbf C^{\mathsf T}\mathbf B^{-1}\mathbf C)u
 \right|_{a^{\mathsf T}u=0}.
 \label{eq:constraint-reduction}
\end{equation}
Conversely, if $\cQ\bm z=0$, the vector $\mathbf C^{\mathsf T}w+\mathbf H u$ annihilates every variation satisfying the constraint. It is therefore proportional to $a$, so the remaining equation $a\chi+\mathbf C^{\mathsf T}w+\mathbf H u=0$ fixes $\chi$ uniquely. For $p\ne0$ this recovers the physical kernel at every frequency.

To identify the kinetic term, keep $p\ne0$ fixed. The constraint on $d$ involves no time derivative. After integration by parts the shift is algebraic, with $\mathbf C u=(p\mathbf C_0-i\mathbf C_1\partial_0)u$ for Fourier phase $p x^s-\omega x^0$. Substituting the shift back into the action gives the kinetic matrix $\mathbf K=\cQ(1,0)$, including the contribution $-\mathbf C_1^{\mathsf T}\mathbf B^{-1}\mathbf C_1$ restricted to the constraint. This is why we can compute $\mathbf K$ at pure time.

\subsection{The tensor and dilaton signs}
\label{app:spatial}
First set $\psi=0$ in Eq.~\eqref{eq:constraint-reduction}. In the flat, constant-dilaton limit the constraints give $d=w=0$, so Eq.~\eqref{eq:einstein-gauge} leaves $\tfrac12(\omega^2-p^2)|t|^2$. This form is positive definite in the two tensor amplitudes at $\varpi=(-1,0)$ and negative definite at $\varpi=(0,s)$. By continuity these signs persist near the marked sphere for sufficiently small $\zeta$, uniformly over the compact set of spatial frames.

\begin{samepage}
At either covector, fix $\psi$ and solve the two tensor equations of the reduced form for $t_{IJ}$. The constraint equations then recover $d,w$ and the $d$ equation fixes $\chi$ since $a_d\ne0$. This solves all six gauge-fixed metric equations with a uniformly bounded inverse. Completing the square in the tensor amplitudes leaves a single term $s_{\mathrm{eff}}\psi^2$. Since the metric equations vanish on this response, Eq.~\eqref{eq:pairing} gives $\alpha\delta E_\phi=s_{\mathrm{eff}}\psi$. The sign of $s_{\mathrm{eff}}$ gives the third physical sign.\par
\end{samepage}

\paragraph{The spatial coefficient.}
At the marked sphere the metric equation~\eqref{eq:compact} gives $\alpha G_{ab}=O(\zeta^4)$, since each correction contains a curvature times $\N$ or two factors of $\N$. Both mixed blocks are $O(\zeta^2)$ by Eq.~\eqref{eq:full-symbol}. The metric response to $\psi=1$ is therefore $O(\zeta^2)$ and contributes only $O(\zeta^4)$ to the dilaton equation. For $\varpi=(0,s)$ we thus obtain
\begin{equation}
 s_{\mathrm{eff}}
 =8\alpha\big[G^{ss}-2(\tr\N-\N^{ss})\big]+O(\zeta^4)
 =-16\alpha(\tr\N-\N^{ss})+O(\zeta^4) .
\end{equation}
Here $\N^{ss}=\N^{ab}s_a s_b$ and similarly for $G^{ss}$. To see the dependence on the cylinder data, keep $1-\Ystar=O(\zeta^2)$ and $\Xstar=x_*$. Then
\[
 4\alpha(\tr\N-\N^{ss})
 =(1-\Ystar)+(1-\Xstar)(1-s_1^2)+(1-\Kstar)(1+s_1^2).
\]
Since $1-\Xstar=-2(1-\Kstar)+O(\zeta^4)$, this gives Eq.~\eqref{eq:angular-sign}. The bounds are uniform by compactness of the spatial orthonormal frames.

\subsection{The radial mode and the time coefficient}
\label{app:radial-mode}
Take $s=e_1$ and $(\omega,p)\ne(0,0)$. Rotations of the sphere axes separate the traceless tensor amplitudes from the dilaton. In the rotation-invariant sector $t_{IJ}=w_I=0$. Using $\chi$ from Eq.~\eqref{eq:gauge-change} covers both gauges at once,
\[
 \delta\cA=-\tfrac12\chi,\qquad
 (\delta\cB,\delta\cC,\delta\cD)
 =-\tfrac14 d\,(\omega^2,p^2,-\omega p).
\]
At principal order $\Kr,\Kh$ are fixed, while
$(\delta\Xh,\delta\Yh,\delta\Hh)=4\alpha\psi\,(-p^2,\omega^2,-\omega p)$.
Varying Eq.~\eqref{eq:gl-orbit} gives the same triple of curvature variations with $d/4$ replaced by $b\psi/\Kh$. At least one component fixes $d=4b\psi/\Kh$ and the angular equation fixes $\chi$. This calculation never requires an inverse of the tensor block at its characteristics.

The remaining scalar entry follows from Eqs.~\eqref{eq:C} and~\eqref{eq:abc},
\begin{equation}
 \alpha\delta E_\phi=\frac{\cP(\omega,p)}{\Kh^2}\,\psi .
\end{equation}
At $(\omega,p)=(1,0)$ the metric block is invertible. Its unique response to a dilaton perturbation is rotation invariant about the radial axis, so it is precisely the response just computed. Thus $s_{\mathrm{eff}}=A/\Kh^2$ at pure time, independently of the spatial direction used in the constraint calculation.

\section{Uniqueness from the annulus}
\label{app:comparison}

Fix a compact truncation $-T_0\le t\le -T_1<0$, $y\in I(t)$,
of the region in Fig.~\ref{fig:annulus}. Denote our solution by $0$
and a second spherical $C^3$ vacuum solution there by $1$. We take
all speeds and frame coefficients $A=\cP^{00}$, $B=\cP^{01}$ and
$C=\cP^{11}$ from solution $0$. We first recover the time component of the dilaton Hessian and the curvatures algebraically. This leaves only the mixed and spatial components $\Hh,\Xh$ to transport along scalar rays.

\paragraph{Initial values.}
Give both annuli the same radial label $y$. Assign $y+T_0$ to the
outgoing and $y-T_0$ to the ingoing metric null rays from that sphere.
These labels give $y-t$ and $y+t$ on each solution. No future surface
of solution $1$ is used. If $\gamma$ is the induced metric, $n$ the
future unit normal and $K=\tfrac12\mathcal L_n\gamma$ on the slice,
then
\[
 \gamma_{yy}=e^{2\varrho},\qquad \gamma_{\theta\theta}=r^2,\qquad
 K_{yy}=e^\varrho\varrho_t,\qquad K_{\theta\theta}=re^{-\varrho}r_t,
 \qquad \partial_t\phi=e^\varrho n\phi .
\]
Thus the data fix $r,\varrho,\phi$ and all their first derivatives.
They also fix $\Hh$ and $\Xh$, since the second partial derivatives
these contain are tangential derivatives of $\partial_t\phi$ and
$\partial_y\phi$.

\paragraph{Algebraic recovery.}
Write $\delta a=a_1-a_0$ and let $\mathcal D$ be the sum of the absolute
differences of these three fields, their first derivatives, $\Hh$
and $\Xh$. An $O(\mathcal D)$ bound can depend on both solutions and on the
truncation. We repeatedly use
\[
 \delta(uv)=u_0\,\delta v+(\delta u)v_1.
\]
In particular we can bound $\delta v$ from the two other terms if
$u_0$ is bounded away from zero, regardless of the value of $u_1$.

First apply this identity to the scalar equation
$\Residual(\Kr,\Kh,\Xh,\Yh,\Hh)=0$. Use the polynomial form~\eqref{eq:C}. It holds even
if $\Kh=0$ on solution $1$. In that case the orbit equations~\eqref{eq:gl-orbit} give
$2\Kr\Xh=2\Kr\Yh=3$ and $\Kr\Hh=0$, which imply $\Residual=0$ directly.
The equation is affine in $\Yh$. Its coefficient on solution $0$ is
$A/4$, with a positive minimum on the truncation. Its coefficient
and constant term have differences $O(\mathcal D)$ by smoothness and $r>0$.
Hence $\delta\Yh=O(\mathcal D)$.

For $Q$ equal to any of $\cB,\cC,\cD$, Eq.~\eqref{eq:gl-orbit} expresses $\Kh Q$ in terms of quantities already controlled. Thus
\[
 \Kh_0\,\delta Q=\delta(\Kh Q)-(\delta\Kh)Q_1=O(\mathcal D).
\]
Since $\Kh_0$ has a positive lower bound, $\delta Q=O(\mathcal D)$. The angular equation gives the same estimate for $\delta\cA$. We now control both orbit Hessians. Equation~\eqref{eq:warped} gives the Hessian of $r$ from the curvature, and Eq.~\eqref{eq:N} gives that of $\phi$ from $\N$. Restoring the connection terms gives the same bound for differences of every second partial derivative of $r$ and $\phi$. In particular
$\partial_y\delta\Kr,\partial_y\delta\Kh=O(\mathcal D)$, since neither
$\Kr$ nor $\Kh$ contains derivatives of $\varrho$.

\paragraph{The two scalar rays.}
Spatially differentiate $\Residual=0$ on each solution \emph{before}
subtracting. Each argument $u$ contributes
\[
 \delta(\Residual_u\,\partial_y u)
 =(\Residual_u)_0\,\partial_y\delta u
   +\delta(\Residual_u)(\partial_y u)_1 .
\]
The second term is $O(\mathcal D)$, since the third derivatives of $\phi$
on solution $1$ are bounded. The terms involving derivatives of $\delta\Kr,\delta\Kh$ are also $O(\mathcal D)$. For the other three terms Eq.~\eqref{eq:abc} gives
\[
 4\big(\Residual_{\Yh},\Residual_{\Hh},\Residual_{\Xh}\big)
  =(A,2B,-C)
\]
on solution $0$. We obtain
\begin{equation}
 A\partial_y\delta\Yh+2B\partial_y\delta\Hh-C\partial_y\delta\Xh=O(\mathcal D).
 \label{eq:differentiated-comparison}
\end{equation}

To obtain time derivatives, commute the orbit derivatives in Eq.~\eqref{eq:N}. For $k=t,y$ the Hessian contributes $[D_t,D_y]D_k\phi$ to $D_t\N_{yk}-D_y\N_{tk}$. This commutator involves only the orbit curvature and $D\phi$. Differentiating the gradient terms involves at most the Hessian of $\phi$. All these terms have differences $O(\mathcal D)$, as do the connection terms in passing to partial derivatives. Since
\[
 (\N_{tt},\N_{ty},\N_{yy})=\frac{e^{2\varrho}}{4\alpha}
       (\Yh-1,\Hh,1-\Xh),
\]
dividing out the common factor on each solution and then subtracting gives
\[
 \partial_t\delta\Hh-\partial_y\delta\Yh=O(\mathcal D),\qquad
 \partial_t\delta\Xh+\partial_y\delta\Hh=O(\mathcal D).
\]
Substitution into Eq.~\eqref{eq:differentiated-comparison} gives
\[
 \partial_t\delta\Hh+\frac{2B}{A}\partial_y\delta\Hh
           -\frac{C}{A}\partial_y\delta\Xh=O(\mathcal D),\qquad
 \partial_t\delta\Xh+\partial_y\delta\Hh=O(\mathcal D).
\]
Subtract $v_\mp$ times the second equation from the first. Since
$v_++v_-=2B/A$ and $v_+v_-=C/A$,
\[
 (\partial_t+v_\pm\partial_y)(\delta\Hh-v_\mp\delta\Xh)=O(\mathcal D).
\]
The terms arising from differentiating $v_\mp$ are $O(\mathcal D)$ by
regularity on the truncation. Since $v_+-v_-$ has a positive minimum,
the two combinations recover both differences with bounded coefficients. These scalar speeds need not be separated from the metric speeds.

\paragraph{Integration back to the annulus.}
For $\varrho$ we have
\[
 (\partial_t\mp\partial_y)(\varrho_t\pm\varrho_y)=-e^{2\varrho}\cA ,
\]
again with differences $O(\mathcal D)$ on the right. The remaining fields
and first derivatives have time derivative differences $O(\mathcal D)$ as
shown above. Hence we can integrate all the required differences along curves
of speeds $v_\pm,\pm1,0$. All these curves lead back to the annulus
by the strict side bound in Section~\ref{sec:incoming-evolution}.
For a competitor with smaller domain the same comparison applies on
any such complete past region contained in both charts.

Set $S(t)=\max_{y\in I(t)}\mathcal D(t,y)$. Integrating the bounds along these curves from zero initial differences, then recovering the individual components, gives Eq.~\eqref{eq:comparison}.
Continuity of $S$ follows by writing $y=w(t)\xi$ with $|\xi|\le1$. Section~\ref{sec:incoming-evolution} now gives agreement on every such truncation.

\end{document}

%% file: figures/annulus.tex
\begin{tikzpicture}[font=\small,>=stealth]
  \definecolor{annulusblue}{RGB}{31,75,111}
  \definecolor{annulusfill}{RGB}{229,240,248}
  \definecolor{annuluswarm}{RGB}{249,244,234}
  \fill[annuluswarm] (-4.45,0) rectangle (4.45,1.15);
  \path[fill=annulusfill] (-4.1,-3.4) --
    plot[domain=1:0,samples=80,variable=\z]
      ({-2.15-1.95*\z},{-3.4*\z*\z})
    -- (2.15,0) --
    plot[domain=0:1,samples=80,variable=\z]
      ({2.15+1.95*\z},{-3.4*\z*\z}) -- cycle;

  \draw[->,line width=0.65pt] (-5.25,-3.65) -- (-5.25,0.94)
    node[above] {$t$};
  \draw[->,line width=0.65pt] (4.55,-3.4) -- (5.95,-3.4)
    node[right] {$y$};
  \draw[line width=0.65pt] (-4.45,0) -- (4.45,0);
  \draw[annulusblue,line width=1.15pt] (-4.1,-3.4) -- (4.1,-3.4);
  \foreach \h/\val in {0/0,-0.85/-T_1,-3.4/-T_0}{
    \draw (-5.18,\h) -- (-5.32,\h) node[left] {$\val$};}
  \node[anchor=west] at (4.55,0) {$b=0$};

  \foreach \j in {-1,1}{
    \draw[annulusblue,line width=0.95pt]
      plot[domain=0:1,samples=80,variable=\z]
       ({\j*(2.15+1.95*\z)},{-3.4*\z*\z});
    \fill[annulusblue] ({\j*4.1},-3.4) circle (1.7pt);
    \fill[annulusblue] ({\j*2.15},0) circle (1.6pt);
  }
  \node[above] at (-2.15,0.04) {$-w(0)$};
  \node[above] at (2.15,0.04) {$w(0)$};
  \fill (0,0) circle (2pt);
  \node[above] at (0,0.04) {marked sphere};
  \node at (0,0.86) {radial scalar equation elliptic};
  \draw[black!70,densely dashed,line width=0.6pt]
    (-3.125,-0.85) -- (3.125,-0.85);
  \draw[black!50,line width=0.4pt] (3.2,-0.85) -- (4.45,-0.85);
  \node[anchor=west] at (4.55,-0.85) {$t=-T_1$};
  \node[align=center] at (0,-1.95)
    {incoming solution determined\\by the annular data};
  \node[anchor=west,align=left] at (4.55,-1.95)
    {comparison side\\$y=w(t)$};
  \draw[black!60,line width=0.45pt] (4.45,-1.95) -- (3.64,-1.95);
  \node[below] at (-4.1,-3.47) {$-w(-T_0)$};
  \node[below] at (4.1,-3.47) {$w(-T_0)$};
  \node[below] at (0,-3.47) {initial annulus};
\end{tikzpicture}